\documentclass[aps,showpacs,twocolumn,longbibliography,nofootinbib,secnumarabic]{revtex4-2}

\usepackage{graphicx}
\usepackage{float}
\usepackage{xcolor}
\usepackage{amsmath}

\newcommand{\lqe}{\lambda_{\mathrm{QE}}}
\newcommand{\Wm}{\,\mathrm{W\,m^{-2}}}

\newcommand{\sAu}{\sigma_{\mathrm{Au}}}
\newcommand{\sQE}{\sigma_{\mathrm{QE}}}

\begin{document}
\title
{\bf Fano resonance as a nanoscale thermal switch }
\author{Mehmet G\"unay}\email{gunaymehmt@gmail.com}

\affiliation{Department of Nanoscience and Nanotechnology, Faculty of Arts and Science, Burdur Mehmet Akif Ersoy University, Burdur, 15030, Turkey}

\begin{abstract}
Fano interference between a plasmonic nanostructure and a quantum object, such as a quantum emitter (QE), is a well-established phenomenon. When the QE is positioned within the plasmonic hotspot, its interaction with the localized surface plasmon modes can substantially reshape the absorption spectrum. Consequently, the absorption and energy dissipation in the plasmonic nanostructure can be modulated by tuning the QE parameters. We demonstrate that this mechanism enables control over the antenna temperature under fixed illumination.  Specifically, under excitation at 688~nm, tuning the QE resonance leads to a change in the mean temperature rise of the gold antenna from $ \sim $10.5~K to 79~K. This corresponds to a 7.5-fold temperature-rise contrast achieved with a QE resonance shift of only 8.4~nm (22~meV). A plasmon--emitter model calibrated on full-wave solutions of Maxwell's equations reproduces the simulated temperatures within 3.3~K.
\end{abstract}
\maketitle

Fano interference between a broad and a narrow resonance is one of the widely used tools of nanophotonics~\cite{Fano1961,Lukyanchuk2010,Limonov2017}. When the broad resonance is a localized surface plasmon and the narrow one is an electronic transition of a quantum emitter (QE) located in the plasmonic near field, the interference opens a transparency window in the spectrum of the antenna. Depending on the coupling strength, the hybrid system shows exciton-induced transparency or, for stronger coupling, vacuum Rabi splitting into two plexciton branches~\cite{Trm_2015,Wu2010,Pelton2019,Santhosh2016,Chikkaraddy2016,Zengin2015,Leng2018}. The same physics appears in metamaterials as plasmon-induced transparency~\cite{Zhang2008,Liu2009} and is captured by the classical model of two coupled, damped oscillators~\cite{GarridoAlzar2002,Joe2006}, which is the plasmonic counterpart of electromagnetically induced transparency (EIT) in atomic media~\cite{Fleischhauer2005}.

Plexcitonic systems are almost always read out optically, through scattering, extinction, photoluminescence or absorption~\cite{Antosiewicz2014,Zengin2015,Pelton2019}. Absorption, however, is also the quantity that heats the antenna. In steady state the temperature rise of a plasmonic nanostructure is set by the power it absorbs and by its thermal environment~\cite{Govorov2007,Baffou2013LPR,Baffou2020NM}. Heat in plexcitonic experiments is usually discussed as a side effect, for example in ultrafast spectroscopy~\cite{Stete2023} or in temperature-tuned coupling~\cite{Wen2017,Lo2019}. 

Control of plasmonic heating has so far relied on the geometry, polarization and wavelength of the excitation~\cite{Baffou2010ACSNano,Coppens2013}, and plasmonic Fano resonances have been used to localize heat in a chosen element of a nanoparticle assembly~\cite{Khorashad2016}. Active thermal switches have been proposed mainly for radiative heat transfer between bodies~\cite{Papadakis2019}. Here we analyze a different mechanism: switching the absorbed power, and hence the temperature, of a single plasmonic antenna at fixed illumination by tuning the resonance of an emitter in its gap. In other words, we ask whether the transparency can be used to \emph{switch} the temperature of a single antenna at fixed illumination, by tuning the emitter, and how large the switch can be.  The answer is not trivial. First, the QE is itself absorbing: at the transparency dip the total absorption falls, but the QE still absorbs a finite fraction of the incident power~\cite{Antosiewicz2014}, and it releases this power as heat in the gap. Second, the near field in the gap, the absorption in the metal, the total absorption and the temperature are four different quantities, and there is no reason for them to be suppressed by the same factor. A quantitative answer therefore requires a full-wave description of the fields, a separate accounting of the absorption in metal and emitter, and a heat-transfer calculation.

We obtain the results as following. A gold bowtie with a 2~meV-wide QE in its 10~nm gap shows a Fano transparency at the QE resonance, at which the intensity inside the metal falls 24-fold. At a fixed 688~nm excitation, tuning the QE resonance by 8.4~nm switches the mean temperature rise of the gold between $ \sim $10.5~K and 79~K. We show that the hot and the cold state correspond to two spectral configurations: the polariton maximum or the transparency dip placed on the laser line. 

\textit{System and methods.} The antenna is a gold bowtie (two triangles with a 60$^\circ$ apex and 5~nm corner radius, 10~nm gap, 101~nm long, 30~nm thick) in water ($n=1.33$), arranged in a $360\times300$~nm array and illuminated at normal incidence with polarization along the bowtie axis. The QE is a Lorentz medium of 2~meV width ($\Delta\varepsilon=0.0116$) placed in the gap, and $\lqe$ denotes its effective resonance. The optical response is computed with the finite-difference time-domain~(FDTD) method, using a Drude--Lorentz fit to the permittivity of gold~\cite{JC1972}. The power absorbed in the gold and in the QE is obtained separately by integrating $q=\tfrac12\omega\varepsilon_0\,\mathrm{Im}\,\varepsilon\,|\mathbf E|^2$ over each material and normalizing by $I_0$, which gives $\sigma_{\rm Au}$ and $\sigma_{\rm QE}$. The steady-state heat equation $-\nabla\cdot(\kappa_{\rm th}\nabla T)=q$~\cite{Baffou_2017} is then solved for a single antenna, with thermal conductivities of 314 (gold), 0.6 (water, $z>0$) and 1.38~W\,m$^{-1}$\,K$^{-1}$ (glass, $z<0$). The bare antenna resonates at 671.6~nm with a 126~meV linewidth and absorbs $2.9\times10^{-14}$~m$^2$ per unit cell, 95\% of the single-dipole limit $3\lambda^2/(8\pi n^2)$.

We describe the antenna mode by a boson $\hat a$ (energy $E_p$) and the gap emitters by $N$ identical
two-level systems (TLS), $\hat\sigma_-^{(j)}=|g\rangle_j\langle e|$, at energy $E_e$~\cite{Gunay2020}:
\begin{align}
\hat H&=E_p\hat a^\dagger\hat a+E_e\sum_j\hat\sigma_+^{(j)}\hat\sigma_-^{(j)}
 +\sum_j\big(f^*\hat a^\dagger\hat\sigma_-^{(j)}+f\hat\sigma_+^{(j)}\hat a\big)\nonumber\\
&\quad+\Big[i\Big(\varepsilon_L\hat a^\dagger+\Omega_d\sum_j\hat\sigma_+^{(j)}\Big)e^{-iE_Lt/\hbar}+{\rm H.c.}\Big]. \label{eq:H}
\end{align}
$\varepsilon_L$ is the drive of the plasmon and $\Omega_d$ is the drive
of each emitter by the part of the local field that does not pass through the antenna mode. We define the collective coupling
$g=\sqrt N|f|$ and the direct-drive ratio $\kappa=\sqrt N\Omega_d/\varepsilon_L$. Replacing operators by expectation values
($\alpha$, $\rho_{ge}$, $\rho_{ee}$; plasmon damping $\Gamma_p$, emitter coherence damping $\Gamma_e$, population decay $2\Gamma_e$),
the steady state in the frame of the laser is
\begin{equation}
\begin{gathered}
\tilde\alpha=\varepsilon_L\frac{1+i\kappa gy/D_e}{D_p-g^2y/D_e},\qquad
y=-\frac{1}{1+2s}, 
\end{gathered} \label{eq:ss}
\end{equation}
with $s={|ig\tilde\alpha-\kappa\varepsilon_L|^2}/{(N\,|D_e|^2)},$ $D_{p,e}=\Gamma_{p,e}+i(E_{p,e}-E_L)$ and the inversion $y=\rho_{ee}-\rho_{gg}$.  For weak excitation, $y\to-1$, it reduces to
\begin{equation}
\begin{aligned}
(E_L-E_p+i\Gamma_p)\,a-g\,b&=1,\\
(E_L-E_e+i\Gamma_e)\,b-g\,a&=\kappa,
\end{aligned}
\label{eq:lin}
\end{equation}
with $a=\tilde\alpha/(i\varepsilon_L)$ and $b=\sqrt N\tilde\rho_{ge}/(i\varepsilon_L)$:
the classical coupled-oscillator model with direct emitter excitation~\cite{Wu2010,Pelton2019,GarridoAlzar2002,Joe2006},
evaluated at the photon energy $E_L$. The inversion term $y=\rho_{ee}-\rho_{gg}$; the emitter coherence is $\tilde\rho_{ge}=y\,(if\tilde\alpha-\Omega_d)/D_e$. Since $\tilde\alpha$ depends on $y$, Eq.~(\ref{eq:ss}) is a scalar equation for $y$, which we solve by bracketing all its roots. Beyond the linear limit, saturation rescales
the emitter response by $|y|$, i.e.\ $g^2\to g^2|y|$ and $\kappa g\to\kappa g|y|$ in
Eq.~(\ref{eq:ss}), which corresponds to a cooperativity $C_{\rm eff}=C|y|$ with
$C=g^2/(\Gamma_p\Gamma_e)$.
The dissipative terms define the absorption channels,
\begin{equation}
P_{\rm Au}=\tfrac{2\Gamma_{\rm nr}}{\hbar}E_L|\tilde\alpha|^2+\sigma_{\rm bg}I_0,\quad
P_{\rm QE}=N\tfrac{2\Gamma_e}{\hbar}E_L\rho_{ee}, \label{eq:P}
\end{equation}
with $\Gamma_{\rm nr}=(1-\eta_{\rm rad})\Gamma_p$, a non-resonant gold background $\sigma_{\rm bg}$, and
$\varepsilon_L^2=\hbar\sigma_0I_0\Gamma_p^2/(2\Gamma_{\rm nr}E_L)$, which makes the bare antenna absorb $\sigma_0$ at
resonance. Effective cross sections are $\sigma_i=P_i/I_0$; they depend on intensity only through $I_0/N$. 

\begin{figure}
\includegraphics[width=\columnwidth]{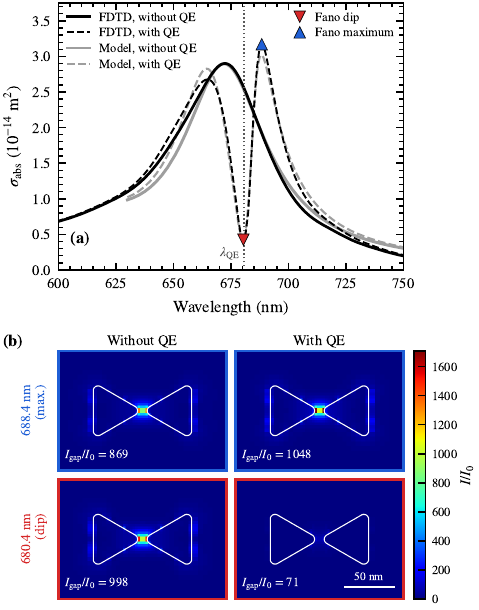}
\caption{\label{fig:fig1}Fano transparency of the bowtie antenna. (a)~Absorption cross section per unit cell from FDTD (black) and from the model (gray), without (solid) and with (dashed) the QE. Triangles mark the Fano dip (red, 680.4~nm) and the long-wavelength maximum (blue, 688.4~nm); the dotted line marks the QE resonance. (b)~Intensity enhancement $I/I_0$ in the antenna midplane ($z=15$~nm) without and with the QE at the Fano maximum (top, blue frames) and at the Fano dip (bottom, red frames), on a common color scale. White lines outline the gold volume.}
\end{figure}

Fig.~\ref{fig:fig1} demonstrate absorption cross sections obtained from the FDTD~(black) and the model~(gray) from Eq.~[\ref{eq:lin}]. We obtain the Fano transparency at 680.4~nm and maximum at 688.4~nm in Fig~\ref{fig:fig1}(a), red and blue triangle, respectively. We also show in Fig~\ref{fig:fig1}(b) the hot-spot intensities without~(left) and with~(right) QE at Fano maximum (upper panel) and at Fano dip (lower panel).   A joint fit to the total and gold-loss spectra of the bare antenna and emitter resonances gives $\lambda_p=672.3$\,nm, $\gamma_p=2\Gamma_p=120$\,meV, $g=29.7$\,meV. With these values $C=14.7$ and $2g=59.4$\,meV is slightly below $(\gamma_p+\gamma_e)/2=61$\,meV, at which below this value the system stays in the induced-transparency regime~\cite{Trm_2015}. Stronger coupling raises the contrast through $C$, but it also widens the window.

\begin{figure}
\includegraphics[width=\columnwidth]{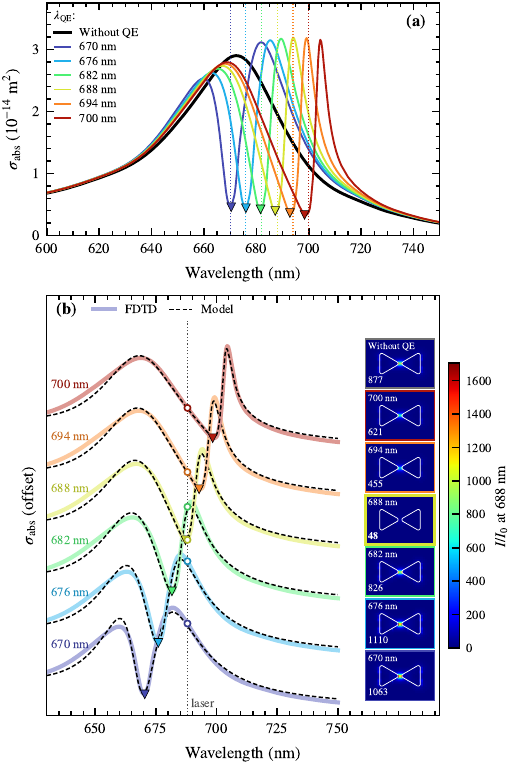}
\caption{\label{fig:fig2}Tuning the QE. (a)~FDTD absorption for QE resonances ${\lambda_{\mathrm{QE}}}=670$--700~nm in 6~nm steps (colors) and without QE (black); triangles mark the Fano dips and dotted lines the QE resonances. (b)~The same FDTD spectra (thick, light) and the calibrated coupled-oscillator model (dashed), offset vertically; open circles mark the 688~nm laser line (dotted). Right: gap hot spot $I/I_0$ in the antenna midplane for 688~nm excitation, next to the corresponding spectrum; the top (gray) map is without QE, and the numbers give the gap-center enhancement.}
\end{figure}

\paragraph*{Sweeping of the QE resonance.}
We next shift the QE resonance from 670 to 700~nm in 6~nm steps, keeping its oscillator strength and linewidth fixed. Fig.~\ref{fig:fig2}(a) shows the absorption spectra without QE and for the six QE resonances of the sweep; the gap hot spot at 688~nm for each case is shown on the right of Fig.~\ref{fig:fig2}(b). When the QE lies 12--18~nm blue of the laser ($\lqe=676$ and 670~nm), the hot spot is enhanced (1110 and 1063, against 877 without QE); at 6~nm blue ($\lqe=682$~nm) it is already slightly reduced (826). When the QE lies red of the laser, the hot spot is partly suppressed (455 and 621 for $\lqe=694$ and 700~nm). When the QE is resonant with the laser ($\lqe=688$~nm), the laser falls into the transparency window and the gap-center enhancement drops from 877 to 48, an 18-fold suppression.
At $\lqe=682$~nm the gap enhancement is slightly below its bare value (826 vs 877), whereas the gold absorbs 40\% more than without QE ($\sigma_{\rm Au}=2.73$ vs $1.95\times10^{-14}$~m$^2$). At $\lqe=688$~nm the gap intensity falls 18-fold and the gold absorption 27-fold (to $0.073\times10^{-14}$~m$^2$). The total absorption, however, falls only 4.8-fold, because the QE now absorbs $0.333\times10^{-14}$~m$^2$, 82\% of the residual. We therefore treat the gold and the QE as two separate heat sources. In the following we show how the coupled plasmon--QE dynamics changes the ohmic loss in the gold and, through it, the temperature rise of the antenna.

\begin{figure*}
\includegraphics[width=\textwidth]{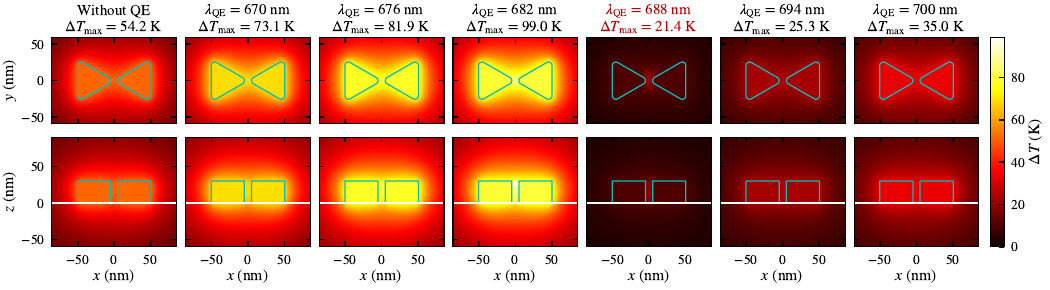}
\caption{\label{fig:fig3}Steady-state temperature rise for 688~nm excitation at $I_0=10^{9}$~W\,m$^{-2}$, without QE (first column) and for $\lqe=670$--700~nm. Top: antenna midplane ($xy$); bottom: vertical cut through the gap ($xz$), with the glass substrate below $z=0$. Titles give the peak temperature rise; cyan lines outline the gold. The case ${\lambda_{\mathrm{QE}}}=688$~nm, resonant with the laser, is titled in red.}
\end{figure*}

The mean temperature rise of the gold at a fixed incident intensity $I_0$ is a linear function of the two absorption cross sections,
\begin{equation}
\Delta T_{\rm Au}=c_{\rm Au}\,\sAu+c_{\rm QE}\,\sQE ,
\label{eq:dT}
\end{equation}
and the same form, with other coefficients, holds approximately for the peak temperature (see Fig.~\ref{fig:fig3}). The coefficients are obtained from the FDTD and heat-transfer solutions, where we obtain $c_{\rm Au}=2.63\times10^{15}$~K\,m$^{-2}$ and $c_{\rm QE}=2.52\times10^{15}$~K\,m$^{-2}$ at $I_0=10^{9}\Wm$, with a maximum error of 0.03~K. 
Fig.~\ref{fig:fig3} shows the resulting steady-state temperature fields. Because gold conducts heat about 500 times better than water (314 vs 0.6~W\,m$^{-1}$\,K$^{-1}$), each triangle is nearly isothermal and the maps differ mainly in level, which is set by the absorbed powers of Eq.~(4). Without QE the antenna heats by 54.2~K at its hottest point (51.3~K mean over the gold). An emitter on the blue side of the laser raises the temperature above this bare value: the peak rise reaches 73.1, 81.9 and 99.0~K for $\lqe=670$, 676 and 682~nm. The hottest case, $\lqe=682$~nm, is the one in which the gap hot spot is already slightly reduced (Fig.~\ref{fig:fig2}). This confirms that the temperature follows the absorbed power, not the gap intensity. With the QE resonant with the laser ($\lqe=688$~nm) the whole antenna turns cold, with a peak rise of only 21.4~K. Red of the laser the temperature recovers slowly (25.3 and 35.0~K for 694 and 700~nm). Eq.(5) makes the origin of these levels explicit. In the hot state ($\lqe=682$~nm), $c_{\rm Au}\sigma_{\rm Au}=71.8$~K and $c_{\rm QE}\sigma_{\rm QE}=7.3$~K, which add to the 79.1~K mean rise of the gold: the heat comes from the metal. In the cold state ($\lqe=688$~nm) the plasmon-driven ohmic loss is suppressed, and the gold contributes only 1.9~K of the $ \sim $10.3~K mean rise; the remaining 8.4~K (81\%) is heat produced in the QE and conducted into the gold. Because $c_{\rm QE}$ and $c_{\rm Au}$ differ by only 4\%, the mean gold temperature is in effect a measure of the total absorbed power, and its $ \sim $7.7-fold switch between the simulated cases at $\lqe=682$ and 688~nm reflects the change of $\sigma_{\rm abs}$ from the hot to the cold state. The peak temperature, in contrast, depends on where the heat is released. Whenever the QE absorbs a significant fraction, the hottest point moves from the gold into the gap: at $\lqe=682$~nm the gap is about 20~K hotter than the gold average (99.0 vs 79.1~K), and at 688~nm the peak is twice the gold average (21.4 vs $ \sim $10.3~K). The peak temperature therefore switches less, by a factor of 4.6. The vertical cuts show the same pattern, with the heat spreading preferentially into the better-conducting glass below $z=0$.

\begin{figure}
\includegraphics[width=\columnwidth]{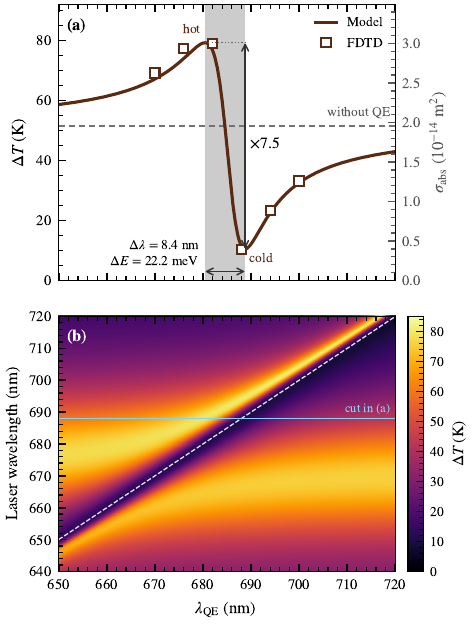}
\caption{\label{fig:fig4}Thermal switch. (a)~Mean temperature rise of the gold at 688~nm versus QE resonance from the calibrated model (line) and FDTD (squares); dashed: without QE. The right axis gives the corresponding total absorption cross section (${\Delta T_{\mathrm{mean}}}\approx26.3$~K per $10^{-14}\mathrm{m^{2}}$). The shaded band marks the hot-to-cold transition: a 7.5-fold contrast reached with a QE shift of 8.4~nm (22.2~meV). (b)~Mean temperature rise versus QE resonance and laser wavelength. Dashed: $\lambda_{\rm laser}={\lambda_{\mathrm{QE}}}$; light-blue line: the 688~nm cut shown in (a).}
\end{figure}

Figure~\ref{fig:fig4}(a) completes this picture with the full switching curve. Since the mean gold temperature is proportional to the total absorption, $\Delta T_{\rm mean}\approx26.3$~K per $10^{-14}$~m$^2$ (right axis), we can compute it continuously in $\lqe$ from the linear limit of the model, Eqs.~(3)--(5). The model reproduces the six FDTD points within 3.3~K, the largest deviation being at $\lqe=676$~nm (74.0 vs 77.3~K), and fills in the curve between them. The temperature rises above its bare value (51.5~K in the model, 51.3~K in FDTD) as the QE approaches the laser from the blue side and peaks at 79.2~K for $\lqe=680.4$~nm. It then drops steeply, by up to $-16.6$~K\,nm$^{-1}$ at $\lqe=685.1$~nm, to a minimum of $ \sim $10.5~K at $\lqe=688.8$~nm, 0.8~nm red of the laser. Red of this minimum it recovers slowly, at most 2.8~K\,nm$^{-1}$. The hot and cold states are therefore separated by a QE shift of only 8.4~nm (22.2~meV), and the mean temperature switches 7.5-fold across this window (shaded band). The two states correspond to two spectral configurations of the hybrid spectrum. In the hot state, the long-wavelength polariton maximum lies on the laser line, and the antenna absorbs $3.02\times10^{-14}$~m$^2$, 95\% of the dipolar limit at 688~nm; the hot state cannot be made much hotter at a given intensity. In the cold state, the transparency dip lies on the laser line, and the residual heating comes mainly from the QE itself, as discussed for Fig.~\ref{fig:fig3}. The width of the window follows from the positions of the polariton maxima, $(E-E_p)(E-E_e)=g^2$: placing one of them on the laser requires $E_e-E_L\simeq g^2/(E_p-E_L)=21.0$~meV, close to the 22.2~meV of the full model. Figure~\ref{fig:fig4}(b) generalizes the switch to other laser wavelengths. A cold band follows $\lambda_{\rm laser}\simeq\lqe$ (dashed), with the emitter slightly red of the laser. A hot band runs parallel to it, on the blue side for lasers red of the plasmon and on the red side for lasers blue of it. Within about 5~nm of the plasmon peak (lasers at 666--676~nm), the two polariton maxima lie symmetrically around the laser, and no emitter position heats the antenna by more than 4~K above its bare value. Away from the plasmon the window narrows, as $g^2/|E_p-E_L|$, and the contrast grows: from 4.9 at 650~nm to 6.0 at 670~nm, 7.5 at 688~nm and 9.7 at 710~nm. The largest contrast is thus obtained with a laser detuned from the plasmon. The price is a narrower, more emitter-like hot state, and values far outside 670--700~nm are extrapolations of the calibrated model.

\paragraph*{Saturation sets the operating intensity.}
A TLS cannot dissipate more than $E_e\Gamma_e/\hbar$, while in the cold state the plasmon drives the emitters with its full field.
Expanding Eq.~(\ref{eq:ss}) for $g^2|y|/\Gamma_e\gg|D_p|$ gives $\tilde\alpha\simeq-\varepsilon_L[\Gamma_e/(g^2y)+i\kappa/g]$; the direct drive
cancels in the Rabi drive of the emitter, and $y^2+y+I_0/(4I_c)=0$, i.e.
\begin{equation}
y_{\rm cold}=-\tfrac12\big[1+\sqrt{1-I_0/I_c}\big],\quad
I_c=N\frac{g^2\,\Gamma_{\rm nr}\,E_L}{4\hbar\,\sigma_0\Gamma_p^2}. \label{eq:Ic}
\end{equation}
A transparent state exists only below $I_c=3.5\times10^7N\Wm$, independent of the emitter linewidth and of $\kappa$.
The full solution keeps 90\% of the linear contrast up to
\begin{equation}
I_0\le0.75\,I_c\simeq2.6\times10^7\,N\Wm, \label{eq:cond}
\end{equation}
halves it at $1.1\times10^8N\Wm$, and for $3.2$--$5.0\times10^7N\Wm$ near the cold state shows optical bistability between a
transparent and a bleached state, without any thermal effect. A single emitter at $10^9\Wm$ switches by only 1.5.
Narrow emitters, which give the largest contrast through $C$, are thus also the easiest to saturate.

Equation~(\ref{eq:cond}) is the condition that sets the operating intensity, and it holds for the simulated system. The Lorentz block ($V=15\times20\times30$~nm$^3$, $\hbar\omega_0=1.82$~eV) carries a total oscillator strength
$Nf_{\rm osc}=\Delta\varepsilon\,\varepsilon_0m_e\omega_0^2V/e^2=250$. At $10^9\Wm$ Eq.~(\ref{eq:cond}) requires $N\ge38$, i.e.\ $f_{\rm osc}\le6.6$ per
emitter, which molecular and quantum-dot transitions satisfy. For devices with few emitters, and for faithful gate control, one can use $I_0=10^8\Wm$, at which $N\ge4$ suffices. Moreover, thermo-optic feedback, with a WS$_2$-like shift of 0.17\,nm\,K$^{-1}$, only widens the gate range from 8.4 to 9.6\,nm. At
$10^9\Wm$ it widens it to 20\,nm.

The switch requires only ingredients that already exist. The most direct realization is a gold antenna written onto a gated monolayer of a transition-metal dichalcogenide (TMD). Electrical gating of monolayer WS$_2$ coupled to plasmonic nanoantennas has been shown to tune the oscillator strength of neutral and charged excitons, and with it the plexcitonic coupling, at cryogenic and at room temperature~\cite{Munkhbat2020}. Encapsulated TMDs reach exciton linewidths of 2--3~meV at 4~K~\cite{Cadiz2017}. With the couplings we estimate for a monolayer in contact with the antenna base ($g\approx20$--39~meV). Nanoparticle-on-mirror cavities, in which TMDs reach Rabi splittings above 100~meV at ambient conditions~\cite{Kleemann2017,NCoM2025} and the gap temperature can be read from anti-Stokes Raman scattering, offer a fast static test of the suppression of heating. Dual-gated bilayer MoS$_2$, whose interlayer excitons can be Stark-tuned over 120~meV~\cite{Leisgang2020} and couple strongly to light~\cite{Xiang2026}, would allow the full switching curve of Fig.~\ref{fig:fig4}(a) to be traced in one device. Because saturation limits the intensity to $I_0\lesssim2.6\times10^7N$~W\,m$^{-2}$, devices with few emitters should operate near $10^8$~W\,m$^{-2}$. More broadly, our results identify a quantum emitter as an active, electrically addressable knob for the steady-state temperature of a single plasmonic antenna, and they give quantitative design rules for it. 
This opens a route to gate-controlled nanoscale heat sources, with possible uses in photothermal chemistry and catalysis at single hot spots, local switching of phase-change materials, thermal logic and memory based on the bistability of the coupled system~\cite{Papadakis2019}, and temperature management of plasmon-enhanced quantum emitters and sensors, where unwanted heating limits performance~\cite{Baffou2020NM}.

In conclusion, we have shown that the Fano transparency opened by a narrow-line quantum emitter in the gap of a plasmonic antenna suppresses not only the near field but also the heating of the antenna, and that tuning the emitter switches the steady-state temperature at fixed illumination. 
The hot and cold states are two spectral configurations. In the hot state, the long-wavelength polariton maximum lies on the laser line and the antenna absorbs 95\% of the dipolar limit. In the cold state, the transparency dip lies on the laser line, the plasmon-driven ohmic loss is suppressed, and the residual heating comes mainly from the emitter itself, which takes most of the remaining absorption. Separating the gold and emitter absorption was essential to this picture. The gap intensity, the ohmic loss in the metal, the total absorption and the temperature respond differently to the emitter. The hottest antenna does not have the strongest hot spot. Because heat released in the gold and in the emitter warms the gold almost equally, the mean temperature acts as a direct measure of the total absorbed power.

A plasmon--two-level-emitter Hamiltonian with direct emitter excitation accounts for all these observations. Its linear limit is the classical coupled-oscillator model, which, calibrated on the FDTD gold and emitter absorption, reproduces the simulated temperatures within 3.3~K. It yields three design rules: (i) the tuning needed to switch is set by $g^2/|E_p-E_L|$. (ii) The contrast is set by the cooperativity, because the emitter's own absorption fixes the cold-state floor; detuning the laser from the plasmon raises it to nearly 10. (iii) Saturation of the emitters limits the intensity to $I_0\lesssim2.6\times10^7N$~W\,m$^{-2}$, which turns the validity of a linear description into a quantitative operating condition. Gated transition-metal dichalcogenides, nanoparticle-on-mirror cavities and Stark-tunable bilayer MoS$_2$ provide realistic platforms. These results establish the quantum emitter as an active, electrically addressable control of plasmonic heating at the scale of a single antenna.

\section*{Acknowledgments}
This research was supported by the Scientific and Technological
Research Council of Turkey (TUBITAK), Grant No.122F459

\bibliography{references}

\end{document}